\ifdefined\pdfminorversion\pdfminorversion=7\relax\fi
\documentclass[sigconf,10pt,nonacm]{acmart}
\usepackage{amsmath}
\usepackage{booktabs}
\usepackage{xurl}
\usepackage{tabularx}
\usepackage{array}
\usepackage{enumitem}

\makeatletter
\newif\ifcompactauthors
\ifdefined\@mkauthors@iii
  \compactauthorstrue
\fi
\ifcompactauthors
\setcopyright{none}
\let\hyxmp@parse@acmart\relax

\renewcommand{\@mkauthors@iii}{%
  \gdef\@currentauthors{}%
  \gdef\@currentaffiliation{}%
  \global\setbox\mktitle@bx=\vbox{%
    \unvbox\mktitle@bx
    \par\medskip
    \begingroup
      \hsize=\textwidth
      \linewidth=\hsize
      \centering
      \normalfont\large
      \noindent
      Yihao Shen\textsuperscript{1}\footnotemark,
      Xiaoxiao Chen\textsuperscript{1}\footnotemark[\value{footnote}],
      Shan Cao\textsuperscript{1},
      Zhiyuan Jiang\textsuperscript{1},
      and Sheng Zhou\textsuperscript{2}\par
      \normalsize
      \textsuperscript{1}Shanghai University, China\quad
      \textsuperscript{2}Tsinghua University, China\par
      \smallskip
      {\small\itshape To appear at ACM HotMobile 2027.\par}
    \endgroup
    \bigskip
  }%
}
\fi
\makeatother

\begin{document}

\title{Orchestration Is Not Enough:
Rethinking Energy-Efficient Compute for RAN}

\ifcompactauthors
\author{Yihao Shen}
\authornote{\normalsize Both authors contributed equally to this research.}
\else
\author{Yihao Shen\textsuperscript{*}}
\affiliation{%
  \institution{Shanghai University}
  \city{Shanghai}
  \country{China}
}
\fi
\email{shenyihao@shu.edu.cn}

\ifcompactauthors
\author{Xiaoxiao Chen}
\authornotemark[\value{footnote}]
\else
\author{Xiaoxiao Chen\textsuperscript{*}}
\fi
\affiliation{%
  \institution{Shanghai University}
  \city{Shanghai}
  \country{China}
}
\email{xxxc@shu.edu.cn}

\author{Shan Cao}
\affiliation{%
  \institution{Shanghai University}
  \city{Shanghai}
  \country{China}
}
\email{cshan@shu.edu.cn}

\author{Zhiyuan Jiang}
\affiliation{%
  \institution{Shanghai University}
  \city{Shanghai}
  \country{China}
}
\email{jiangzhiyuan@shu.edu.cn}

\author{Sheng Zhou}
\affiliation{%
  \institution{Tsinghua University}
  \city{Haidian Qu}
  \state{Beijing Shi}
  \country{China}
}
\email{sheng.zhou@tsinghua.edu.cn}

\renewcommand{\shortauthors}{Shen et al.}

\begin{abstract}
Virtualized and open radio access networks (RANs)
increasingly rely on pooling, batching, and heterogeneous
placement to improve resource use on commodity CPUs and
GPUs. We ask whether orchestration alone is sufficient for
energy-efficient RAN compute. Using QEF-Bench, an
open-source benchmark with a quality-of-service
(QoS)--Energy Feasibility (QEF) metric for
standards-compliant O-RAN Distributed Unit (O-DU)
workloads, we evaluate deadline coverage and active energy
per bit across the workload space. We find a persistent
workload--substrate mismatch: commodity CPUs and GPUs
incur high energy costs when workload parallelism, bit-level
transformations, data-movement patterns, and algorithmic
structure do not fit their fixed execution models. Pooling
improves energy amortization, and idealized CPU--GPU placement
restores deadline coverage over the evaluated suite, yet the
best-tested commodity configurations retain substantial
active-energy costs.
We therefore call for programmable RAN substrates that support
diverse baseband algorithms and protocol evolution through
elastic execution, communication-oriented primitives, and
fine-grained power proportionality. Orchestration is necessary;
substrate design moves the QoS--energy frontier.
\end{abstract}


\ifcompactauthors
\maketitle
\else
\maketitle
\par
\begin{center}
  \textsuperscript{*}Yihao Shen and Xiaoxiao Chen contributed equally.\par
  \textit{To appear at ACM HotMobile 2027.}
\end{center}
\fi
\setcounter{topnumber}{1}

\section{Introduction}
\label{sec:introduction}

\begin{figure}[t]
  \centering
  \includegraphics[width=\columnwidth]{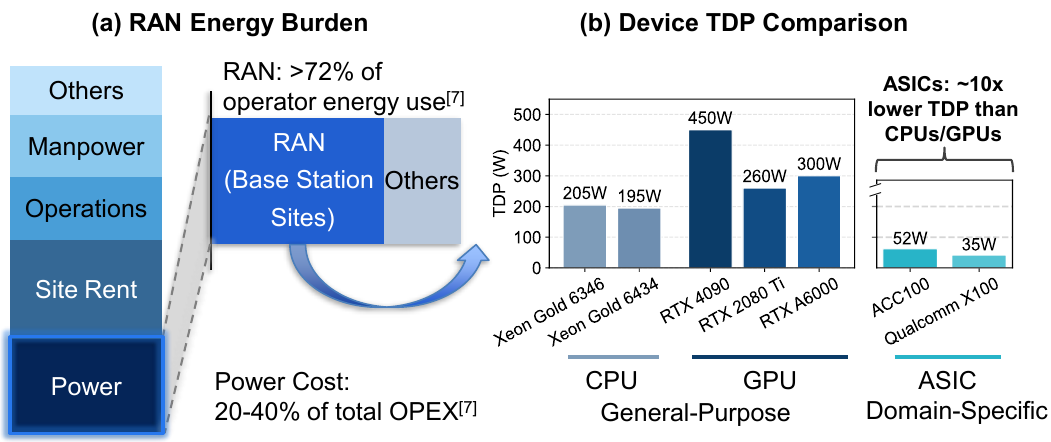}
  \caption{Energy motivation for software-defined RAN.
  (a) Operator energy costs and estimated RAN energy share~\cite{gsma2023mobilenetzero}.
  (b) TDP of representative CPU/GPU and ASIC-based platforms;
  TDP does not measure workload energy per bit.}
  \Description{Two panels motivate energy-efficient RAN compute.
  Panel (a) shows an operator OPEX breakdown and a RAN versus
  other power-cost breakdown. The labels report power costs of
  20--40 percent of total OPEX and a RAN share above 72 percent
  of power costs. Panel (b) compares device TDP: Xeon Gold 6346,
  205 W; Xeon Gold 6434, 195 W; RTX 4090, 450 W; RTX 2080 Ti,
  260 W; RTX A6000, 300 W; ACC100, 52 W; and Qualcomm X100,
  35 W. CPUs and GPUs are grouped as general-purpose platforms
  and ASICs as domain-specific platforms. TDP is distinct from
  workload-normalized energy efficiency.}
  \label{fig:ran_energy}
\end{figure}

Radio access networks (RANs) dominate mobile-network energy
use, while electricity accounts for a substantial share of operating
expenditure (OPEX)~\cite{gsma2023mobilenetzero}, as shown in
Figure~\ref{fig:ran_energy}(a). Virtualized RAN (vRAN), Open
RAN (O-RAN), and artificial intelligence (AI)--RAN integration
drive a shift toward programmable infrastructure for rapid protocol
evolution~\cite{kundu2025ai}. Moving baseband processing onto
server-class CPUs and GPUs may increase this energy burden:
their thermal design power (TDP) reaches hundreds of watts,
versus tens for application-specific integrated circuit (ASIC)
platforms in Figure~\ref{fig:ran_energy}(b).

Prior work improves vRAN resource and energy efficiency through
pooling, batching, sleeping, accelerator sharing, and heterogeneous
scheduling~\cite{schiavo2024cloudric,qi2025nexus,kalia2025towards}.
These mechanisms improve utilization within the hardware's
efficiency envelope, but cannot eliminate execution and
data-movement costs caused by workload--substrate mismatch. We therefore ask: \emph{is orchestration alone sufficient
for energy-efficient RAN compute?} Our measurements suggest it is not.

We evaluate workload coverage beyond selected favorable
operating points. Complementing
DecodeX's cross-platform low-density parity-check (LDPC) profiling~\cite{qi2026decodex},
our open-source \textbf{QEF-Bench}~\cite{qefbench} aligns O-RAN Distributed Unit (O-DU)
processing scope, quality-of-service (QoS) targets, aggregation, and active-energy
accounting. Its \textbf{QoS--Energy Feasibility (QEF)} metric
quantifies coverage under joint latency and energy constraints. Across pipelines, modules, and sub-pipelines, we diagnose
workload--substrate mismatches in execution granularity,
parallelism, instruction support, data movement, and algorithm
paths. These findings motivate programmable RAN
substrates with reusable primitives for diverse baseband
algorithms and evolving protocols, analogous to GPUs,
neural processing units (NPUs), and tensor processing units
(TPUs) for AI.

This paper makes four contributions:
\begin{itemize}[
    leftmargin=1.2em,
    labelsep=0.45em,
    itemsep=1pt,
    topsep=2pt,
    parsep=0pt
]
  \item \textbf{Cross-platform evaluation and diagnosis.}
  We introduce QEF-Bench and QEF for aligned cross-platform
  comparison and diagnosis of O-DU compute.

  \item \textbf{Workload--substrate mismatch.}
  We identify recurring mismatches between radio workloads
  and commodity execution models across the O-DU pipeline.

  \item \textbf{Orchestration limits.}
  Pooling improves energy amortization, while idealized
  best-tested CPU--GPU placement restores deadline coverage
  over the evaluated suite; substantial active-energy costs remain.

  \item {\raggedright
  \textbf{Substrate co-design.}
  We outline an agenda for programmable communication
  substrates with elastic execution, communication-oriented
  primitives, and fine-grained power proportionality.\par}
\end{itemize}

\section{Making Baseband Compute Comparable}
\label{sec:comparable}

We specify the processing boundary, workload suite, and energy
accounting to assess compute energy and deadline coverage together.

\subsection{Measurement Scope}
\label{sec:scope}

We study uplink O-DU Low, the upper physical layer (PHY),
under the O-RAN 7.2x split. The scope runs from frequency-domain
in-phase and quadrature samples to transport-block reconstruction
and cyclic redundancy check verification. We exclude
O-RAN Radio Unit lower-PHY processing, fronthaul transport,
medium access control scheduling, radio-frequency
hardware, and site infrastructure. Pipeline profiling locates
bottlenecks; module measurements diagnose compute and
data-movement costs; bit-processing sub-pipelines support
QoS--energy and orchestration analyses. This scope isolates
compute costs from total deployment energy.

\begin{table}[t]
\centering
\caption{Benchmark workload and aggregation settings.}
\label{tab:workload_space}
\footnotesize
\setlength{\tabcolsep}{3pt}
\renewcommand{\arraystretch}{1.15}
\begin{tabular}{@{}p{2.75cm}p{2.25cm}p{2.75cm}@{}}
\toprule
\textbf{Parameter} &
\textbf{URLLC-like} &
\textbf{eMBB-like} \\
\midrule
Data symbols
    & 4 (mini-slot)
    & 12 (full slot) \\
RB allocation
    & 6, 12, 20, 25, 37, 50
    & 75, 100, 135, 170, 200, 273 \\
MCS range
    & 0--9
    & 10--28 \\
Spatial layers
    & 1
    & 1, 2, 4 \\
LDPC iterations
    & 2, 5
    & 5, 10 \\
QoS target $T_{\mathrm{QoS}}$
    & 125~$\mu$s
    & 1~ms \\
\midrule
Aggregation degree $c$
    & 1--4
    & 1--32 \\
\bottomrule
\end{tabular}
\end{table}

\subsection{Standards-Compliant Workload Suite}
\label{sec:workload_space}

QEF-Bench uses OCUDU for x86 and Arm CPUs~\cite{ocudu_project}
and NVIDIA Aerial cuPHY for GPUs~\cite{nvidia_aerial_cuda_accelerated_ran}.
Each transport-block configuration follows 3GPP 5G New Radio
(NR) physical-channel, coding, and processing procedures~\cite{3gpp38211,3gpp38212,3gpp38214}.
Table~\ref{tab:workload_space} covers ultra-reliable low-latency
communication (URLLC)-like mini-slot workloads with small allocations
and enhanced mobile broadband (eMBB)-like workloads with larger
allocations and multiple spatial layers, with QoS targets of 125~$\mu$s and
1~ms, respectively.

Let $\mathcal{W}$ contain the valid per-cell configurations in
Table~\ref{tab:workload_space}, excluding $c$. For each
$w\in\mathcal{W}$, $c$ is the number of independent transport-block
instances presented concurrently. Thus $\mathcal{W}$ defines the
suite, while $c$ controls pooling parallelism.

\begin{figure}[t]
    \centering
    \includegraphics[width=\columnwidth]
    {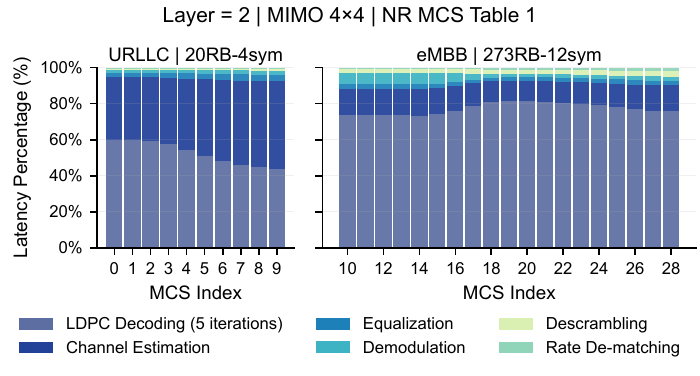}
    \caption{PHY latency breakdown under $4\times4$
    multiple-input multiple-output (MIMO) with two spatial
    layers.}
    \Description{
    Two stacked bar charts show the percentage breakdown of
    physical-layer latency across modulation and coding scheme
    indices under 4-by-4 MIMO with two spatial layers. The left
    chart shows a URLLC-like configuration with 20 resource
    blocks and four data symbols, while the right chart shows an
    eMBB-like configuration with 273 resource blocks and twelve
    data symbols. Each bar is divided into LDPC decoding,
    channel estimation, equalization, demodulation,
    descrambling, and rate de-matching. LDPC decoding is the
    largest latency component across the evaluated MCS range,
    including the high-load eMBB configurations.
    }
    \label{fig:odu_mimo_breakdown}
\end{figure}

\begin{figure*}[t]
    \centering
    \includegraphics[width=\textwidth]
    {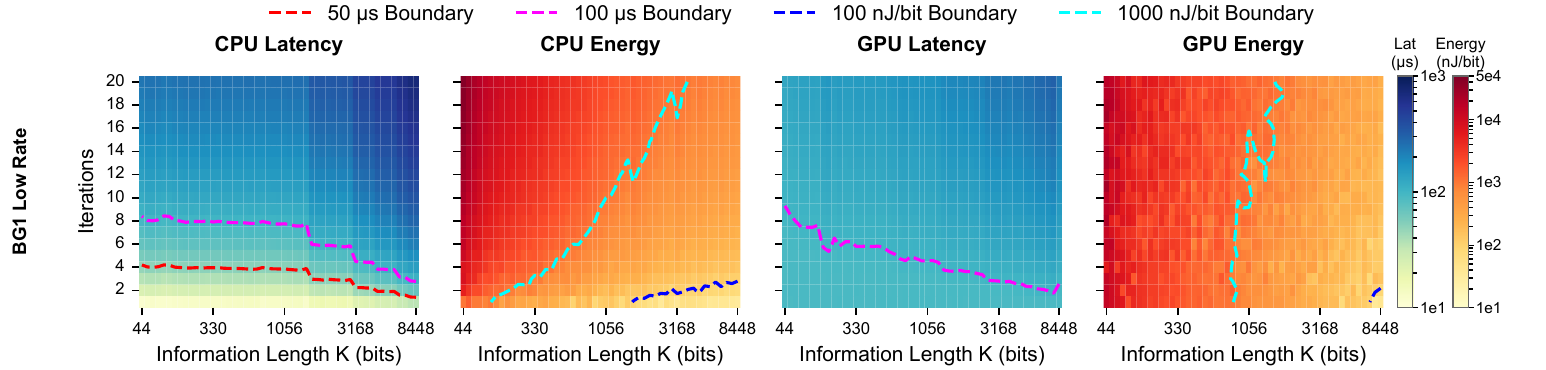}
    \caption{CPU/GPU latency--energy surfaces for low-rate 5G NR
    LDPC base graph 1 (BG1), with 50/100~$\mu$s latency and
    100/1000~nJ/bit active-energy thresholds. GPU latency
    excludes host--device transfer.}
    \Description{
    Four logarithmic heatmaps compare CPU and GPU latency and
    active energy for low-rate 5G NR LDPC base graph 1 configurations.
    The four columns
    show CPU latency, CPU energy, GPU latency, and GPU energy.
    The horizontal axis is the information length, ranging from
    44 to 8448 bits, and the vertical axis is the number of LDPC
    iterations, ranging from 2 to 20. Contour lines mark latency
    thresholds of 50 and 100 microseconds and active-energy
    thresholds of 100 and 1000 nanojoules per bit. CPU results
    show stepwise changes with information length, whereas GPU
    latency is comparatively insensitive to information length
    and GPU energy improves for larger blocks. GPU latency
    excludes host-to-device transfer.
    }
    \label{fig:cb_surfaces}
\end{figure*}

\subsection{QoS--Energy Metrics}
\label{sec:metrics}

CPU and GPU frequencies are fixed. We report median latency and
use the 99.999th percentile (P99.999) to evaluate deadline
feasibility. At aggregation degree $c$, the feasible set and
coverage are
\begin{equation}
  \begin{gathered}
    \mathcal{F}_c=\{w\in\mathcal{W}:L_{99.999}(w,c)
      \leq T_{\mathrm{QoS}}(w)\},\\
    \mathrm{Cov}(c)=|\mathcal{F}_c|/|\mathcal{W}|.
  \end{gathered}
  \label{eq:coverage}
\end{equation}

x86 energy uses package telemetry, including Intel Running Average
Power Limit (RAPL); GPU power uses NVIDIA Management Library
(NVML) device measurements; Arm power is measured
externally at the board input. We repeat short workloads over a
measurement interval
and subtract idle power at the same operating point. Active energy
per successfully processed information bit is
\begin{equation}
  E_{\mathrm{bit}}(w,c)=
  \frac{\displaystyle\int_0^{T_{\mathrm{meas}}}
    [P_{\mathrm{active}}(t)-P_{\mathrm{idle}}]dt}
    {K_{\mathrm{tot}}(w,c)},
  \label{eq:energy_per_bit}
\end{equation}
where $K_{\mathrm{tot}}$ is the total information-bit count.
Pipeline and general module energy use nJ/bit; LDPC and
bit-processing sub-pipeline energy is additionally normalized by
the configured iteration count and uses nJ/bit/iteration.

The energy bound covering every latency-feasible configuration is
\begin{equation}
  E_{\mathrm{req}}(c)=\max_{w\in\mathcal{F}_c}E_{\mathrm{bit}}(w,c),
  \label{eq:energy_requirement}
\end{equation}
which is undefined when $\mathcal{F}_c$ is empty. Joint feasibility is
\begin{equation}
  \mathrm{QEF}_c(E)=
  \frac{|\{w\in\mathcal{F}_c:E_{\mathrm{bit}}(w,c)\leq E\}|}
    {|\mathcal{W}|}.
  \label{eq:qef}
\end{equation}
We report $\mathrm{Cov}(c)$ and $E_{\mathrm{req}}(c)$ together:
because $\mathcal{F}_c$ changes with $c$, a lower energy requirement
alone does not establish savings on the same workload set.

\section{Exposing Compute-Substrate Inefficiency}
\label{sec:evidence}

We combine pipeline profiling with module-level measurements
to diagnose workload--substrate mismatches in execution
granularity, instruction support, data movement, and
algorithm paths.

\subsection{Pipeline Profiling Reveals a Dominant Bottleneck}
\label{sec:backend_bottleneck}

The O-DU Low receive path combines kernels with distinct
execution characteristics. Channel estimation and equalization
mainly involve numerical computation, whereas demodulation,
rate de-matching, and decoding involve bit-level operations,
data reorganization, and iterative dependencies. Costs vary with MCS, spatial layers, and resource allocation.

Despite this diversity, pipeline-level profiling shows that
LDPC decoding dominates the evaluated workloads. It accounts for 71--90\% of O-DU Low latency in
representative single-input single-output configurations across
URLLC-like and eMBB-like operating points.
This trend persists under $4\times4$ MIMO with two spatial
layers (Figure~\ref{fig:odu_mimo_breakdown}).
Although channel estimation and equalization become more
expensive, LDPC remains the largest component across the
evaluated MCS range and contributes more than 72\% of latency
in high-load eMBB configurations.

This motivates two complementary analyses. We examine
how workload granularity and parallelism affect code-block-level
LDPC decoding, and how instruction support, data reorganization,
and algorithm paths shape efficiency in other PHY kernels.

\subsection{Workload Granularity Misaligns with CPU and GPU Execution}
\label{sec:granularity_surface}

Figure~\ref{fig:cb_surfaces} reports code-block-level LDPC
latency and active energy as information length and iteration
count vary. GPU latency includes device-side execution only
and excludes host--device transfer.

The CPU surface exhibits a staircase pattern consistent with
the implementation's 64-element \texttt{INT8} processing
quantum: one 512-bit AVX-512 vector processes 64 soft
values. Small blocks underfill the single instruction, multiple data (SIMD) lanes but still incur
packing, masking, shuffling, and control overheads. Larger
blocks require additional vector quanta to be processed
sequentially, causing latency to rise stepwise with information
length and iteration count.

GPU latency remains nearly flat across information lengths
because a single code block exposes insufficient parallelism;
larger blocks mainly amortize execution and preprocessing
costs over more bits. Nsight Systems and Nsight Compute
profiling supports this diagnosis: ingress and preprocessing
contribute over 37\% of end-to-end latency, while 71.1\%
of decoder cycles and 91.8\% of preprocessing cycles are
stalled. Too few ready warps are available to hide memory
and dependency latency.

Thus, CPU efficiency is constrained by fixed-width SIMD
quantization, whereas GPU efficiency is constrained by
insufficient ready-warp parallelism. High-rate and base graph~2 (BG2) configurations exhibit
the same qualitative behavior.

\subsection{Instruction-Set Support and Algorithm Paths Reshape Efficiency}
\label{sec:isa_paths}

Beyond workload granularity, PHY energy efficiency depends
on instruction-set capabilities, data movement and
reorganization, and algorithmic implementation paths.

\begin{figure}[t]
    \centering
    \includegraphics[width=\columnwidth]
    {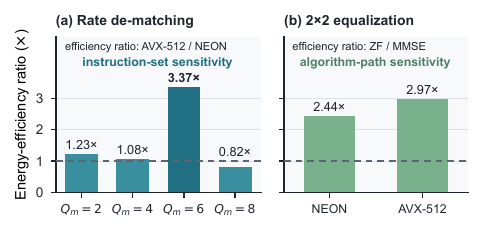}
    \caption{Instruction-set and algorithm-path sensitivity.
    Energy efficiency is measured in bits/J; ratios are
    numerator/denominator. (a) AVX-512/NEON rate de-matching
    peaks at 3.37$\times$ for $Q_m=6$. (b) ZF/MMSE reaches
    2.44--2.97$\times$ for $2\times2$ equalization.}
    \Description{
    Two bar charts show efficiency ratios for rate de-matching
    and equalization. Panel a reports the AVX-512 to NEON
    efficiency ratio for modulation orders two, four, six, and
    eight, with values of 1.23, 1.08, 3.37, and 0.82,
    respectively. Panel b reports the zero-forcing to
    minimum-mean-squared-error efficiency ratio for 2-by-2
    equalization, with values of 2.44 on NEON and 2.97 on
    AVX-512. A ratio above one indicates that the method or
    instruction set in the numerator is more efficient.
    }
    \label{fig:phy_kernel_efficiency}
\end{figure}

Figure~\ref{fig:phy_kernel_efficiency}(a) compares AVX-512
and NEON implementations of rate de-matching. Their
efficiency is similar for modulation orders
$Q_m\in\{2,4,8\}$, but differs by 3.37$\times$ at $Q_m=6$.
This isolated hotspot reveals a strong
workload--instruction-set interaction: six-bit data
reorganization is substantially more sensitive to vector
width and permutation support than regular power-of-two
groupings. Although the comparison cannot isolate individual
instruction-set effects, it shows that such capabilities can
materially reshape execution efficiency.

Figure~\ref{fig:phy_kernel_efficiency}(b) shows a
complementary algorithm-path effect. Across the evaluated
NEON and AVX-512 implementations, zero-forcing (ZF) is
2.44--2.97$\times$ more energy-efficient than minimum mean-squared error (MMSE) equalization for $2\times2$ configurations
because it follows a shorter, more regular computation path.
The algorithms are not interchangeable, but the result shows
that algorithm selection and implementation structure can
substantially reshape execution cost. However, these
optimizations operate within the efficiency envelope shaped
by the substrate's execution, instruction, and data-movement
capabilities. These findings motivate changes to the compute substrate
alongside algorithmic and implementation optimizations.

\section{Orchestration Improves Efficiency within the Substrate Envelope}
\label{sec:orchestration}

Pooling workloads and assigning them across complementary
devices can mitigate the execution mismatches identified in
Section~\ref{sec:evidence}. We examine how far these
mechanisms extend QoS--energy feasibility within the
efficiency envelope of existing compute substrates.

\subsection{Single Platforms Cover Different Regions}
\label{sec:single_cell}

We first consider execution without multi-cell pooling
($c=1$). The CPU and GPU cover complementary but incomplete
workload regions. The CPU achieves 46.0\% coverage, mainly
for fine-grained URLLC-like workloads benefiting from its
lower dispatch and execution floor. The GPU achieves 65.5\%,
mainly for larger eMBB-like workloads that amortize
preprocessing and kernel-launch overheads. A single
fine-grained transport block, however, cannot overcome the
GPU latency floor identified in Section~\ref{sec:granularity_surface}.

Neither platform therefore provides broad deadline coverage
alone.
Their complementary feasible regions motivate both
workload pooling and heterogeneous placement.

\begin{figure}[t]
    \centering
    \includegraphics[width=\columnwidth]
    {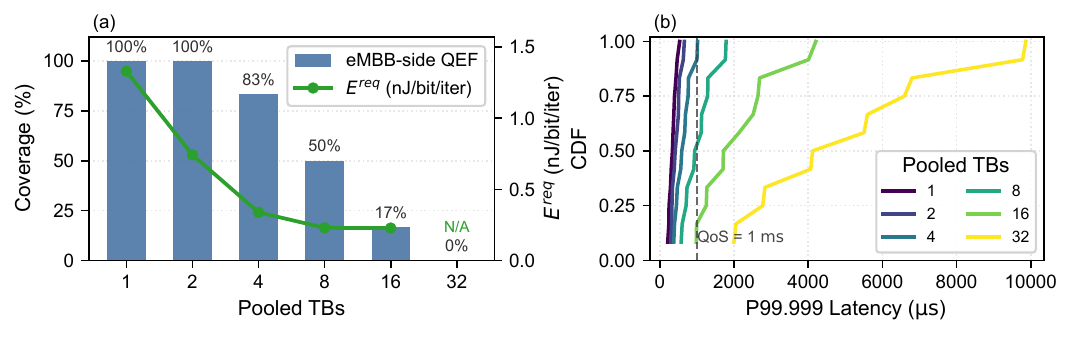}
    \caption{RTX 4090 pooling tradeoff: aggregation lowers
    iteration-normalized $E_{\mathrm{req}}$ but reduces coverage
    under the 1~ms eMBB QoS target.
    }
    \Description{
    Two panels illustrate the latency-energy tradeoff caused by
    pooling concurrent transport blocks on an RTX 4090. Panel a
    shows workload coverage as bars and the required
    iteration-normalized energy as a line for aggregation degrees
    of 1, 2, 4, 8, 16, and 32 transport blocks. Coverage decreases
    from 100 percent for one and two blocks to 83, 50, 17, and
    zero percent as aggregation increases, while the required
    energy decreases for the workloads that remain feasible. No
    energy value is defined at 32 blocks because no workload
    meets the latency target. Panel b shows cumulative
    distributions of P99.999 latency for the same aggregation
    degrees, together with a vertical one-millisecond eMBB QoS
    boundary. Increasing aggregation shifts the distributions
    toward higher latency.
    }
    \label{fig:pooling_tradeoff}
\end{figure}

\subsection{Pooling Trades Latency for Energy}
\label{sec:pooling}

We evaluate RTX~4090 execution with increasing numbers of
concurrent transport blocks. Multi-cell pooling increases
thread-level parallelism and amortizes fixed execution costs.

Figure~\ref{fig:pooling_tradeoff} evaluates this tradeoff for
the eMBB-like workload set. Coverage here refers to this subset,
whereas Section~\ref{sec:single_cell} considers the full suite.
For this bit-processing
sub-pipeline, $E_{\mathrm{req}}$ is reported in
nJ/bit/iteration. As shown in Figure~\ref{fig:pooling_tradeoff}(a), the
iteration-normalized energy requirement of the
latency-feasible workload set decreases as aggregation grows.
However, coverage drops from 100\% at $c\in\{1,2\}$ to
83\%, 50\%, and 17\% at $c\in\{4,8,16\}$, and reaches zero
at $c=32$. Figure~\ref{fig:pooling_tradeoff}(b) shows that
this loss results from increasing P99.999 latency beyond the
1~ms eMBB QoS target.

Pooling therefore spends latency budget to improve energy
amortization. A lower $E_{\mathrm{req}}$ should be interpreted
alongside coverage, since aggregation also excludes
workloads that miss the deadline.

\subsection{Heterogeneity Restores Deadline Coverage}
\label{sec:heterogeneity}

\begin{figure}[t]
    \centering
    \includegraphics[width=\columnwidth]
    {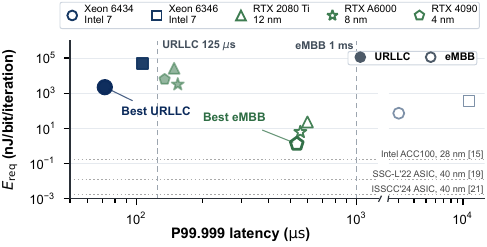}
    \caption{Best-tested commodity operating points.
    Literature decoder energy levels provide context under different
    workloads and accounting boundaries; they are not matched
    QEF comparisons.}
    \Description{
    A logarithmic scatter plot compares P99.999 latency on the
    horizontal axis with iteration-normalized required energy on
    the vertical axis. Markers represent two Xeon CPUs and three
    NVIDIA GPUs, with filled markers denoting URLLC-like
    workloads and hollow markers denoting eMBB-like workloads.
    Vertical dashed lines mark the 125-microsecond URLLC target
    and the one-millisecond eMBB target. Xeon 6434 is labeled as
    the best tested URLLC operating point, while RTX 4090 is
    labeled as the best tested eMBB operating point. Reported
    ACC100 and ASIC decoder results appear at substantially
    lower energy levels as contextual references under different
    workloads and measurement boundaries, rather than matched
    QEF-derived comparisons.
    }
    \label{fig:commodity_envelope}
\end{figure}

Heterogeneous execution has been widely explored in vRAN
systems to combine CPUs, GPUs, and specialized accelerators
for workload-aware placement
\cite{schiavo2024cloudric,qi2025nexus}.
We evaluate an idealized best-tested assignment that selects
the lowest-energy measured CPU or GPU configuration meeting
each workload's QoS target, restoring full deadline coverage
over the evaluated suite.

Figure~\ref{fig:commodity_envelope} shows the measured
commodity envelope, with Xeon 6434 and RTX 4090 as the
best-tested URLLC and eMBB points, respectively. The reported
ACC100~\cite{qi2025nexus} and ASIC decoder energy
costs~\cite{zhang20242,su202258} are substantially lower than
those of these commodity platforms. They are single-point literature
results, rather than QEF-derived $E_{\mathrm{req}}$ values over
our suite; differing workloads, processing boundaries, iteration
normalization, and energy accounting preclude a matched quantitative
comparison. Applying QEF-Bench under unified definitions would
establish how much of this apparent gap persists.

\textbf{Takeaway.} Pooling improves energy amortization
within latency budgets, while idealized heterogeneous
placement restores deadline coverage over the evaluated
suite. Both improve resource use within existing execution
models, motivating substrate co-design to address the
mismatches identified in Section~\ref{sec:evidence}.

\section{Rethinking the Compute Substrate for Future RANs}
\label{sec:agenda}

The results call for processors that are \emph{general-purpose
within the communication domain}. As with GPUs, NPUs, and TPUs
for AI, hardware should accelerate shared primitives while software
composes them into diverse baseband algorithms and evolving
protocols. Preserving this flexibility requires three substrate
capabilities.

\subsection{Elastic Execution Granularity}

Radio workloads expose parallelism within code blocks and
across transport blocks, users, antennas, and cells, varying
across configurations and over time. Fixed execution
granularities underutilize resources, while batching
amortizes execution costs at the expense of latency budget
(Sections~\ref{sec:evidence} and~\ref{sec:orchestration}).
These mismatches motivate elastic execution: a RAN compute
substrate should scale its active execution width with useful
radio work. Hierarchical dataflow architectures~\cite{jiang_dataflow}
and programmable RISC-V many-core systems for physical uplink
shared channel processing~\cite{bertuletti_pusch} illustrate possible
organizations. How to compose resources at fine granularity
while preserving programmability, energy efficiency, and
predictable tail latency across workload configurations
remains an open design question.

\subsection{Communication-Oriented Instructions}

Elastic execution alone cannot resolve the instruction costs of
bit manipulation, permutation, and data movement alongside
numerical computation (Section~\ref{sec:isa_paths}). Communication
instruction sets should expose common PHY operations and data
movement as reusable primitives, reducing software overhead and
intermediate data movement. Prior architectures explore vector grouping
and programmable permutation~\cite{jiang_uvp}, and baseband
numerical extensions~\cite{bertuletti_baseband}. The open question
is which patterns merit hardware support and how to expose them
while preserving software-defined algorithms and protocol evolution.

\subsection{Fine-Grained Power Proportionality}
\label{sec:power_proportionality}

\begin{table}[t]
    \centering
    \caption{Idle power and workload-induced power increase
    of representative RAN compute platforms.}
    \label{tab:platform_power}
    \normalsize
    \renewcommand{\arraystretch}{1.05}
    \begin{tabularx}{\columnwidth}{
        @{}l>{\raggedright\arraybackslash}Xrr@{}}
        \toprule
        \textbf{Platform} &
        \textbf{Config.} &
        $\boldsymbol{P_{\mathrm{idle}}}$ &
        $\boldsymbol{\Delta P_{\mathrm{work}}}$ \\
        & & \textbf{(W)} & \textbf{(W)} \\
        \midrule
        Xeon 6434
            & 8C/16T
            & 68.67 & 12.39 \\
        Ryzen 9950X
            & 16C/32T
            & 46.33 & 15.70 \\
        RTX 4090
            & 128 SMs
            & 38.27 & 1.43 \\
        ACC100$^\dagger$
            & FEC accelerator
            & 18.00 & 1.20 \\
        RK3588
            & 4$\times$A76 + 4$\times$A55
            & 2.52 & 1.69 \\
        \bottomrule
    \end{tabularx}

    \vspace{2pt}
    \parbox{\columnwidth}{\normalsize
    $P_{\mathrm{idle}}$ is idle power; $\Delta P_{\mathrm{work}}$
    is workload-induced power above idle. Boundaries: x86 CPU
    package, RTX~4090 device (host excluded), and RK3588 board
    input. CPU and RK3588 workloads use one active core.
    C/T: cores/threads; SMs: streaming multiprocessors;
    FEC: forward error correction.
    $^\dagger$ACC100 values are from NEXUS single-cell
    execution~\cite{qi2025nexus}.}
\end{table}

QEF subtracts idle power to isolate active computation energy.
Deployment efficiency also depends on how power tracks variable
radio demand~\cite{schiavo2024cloudric,network_power_proportionality}.
Table~\ref{tab:platform_power} illustrates the light-load burden:
the RTX~4090 idles at 38.27~W while the LDPC workload adds
1.43~W. The Xeon~6434 idles at 68.67~W (8.58~W per core
when evenly apportioned across eight cores), with one active
core adding 12.39~W.

AgilePkgC~\cite{agilepkgc} reduces idle-state transition
overheads for package and shared system resources.
Arm-based platforms offer another path toward lower idle
power. Integrated CPU--GPU platforms such as NVIDIA Jetson
also provide configurable power modes~\cite{nvidia_jetson_power},
but their efficiency under radio deadlines remains to be established.
These directions motivate programmable RAN substrates
that combine low baseline power with efficient active
execution. Fine-grained control over compute, memory,
and interconnect resources should let power track useful
radio work while preserving sufficient capacity and
slot-level responsiveness.

\section{Conclusion}

The central challenge for future RAN compute is not merely
to orchestrate existing hardware better, but to build
substrates whose execution, data movement, and power
behavior match radio workloads. As RAN evolves toward more programmable and disaggregated
architectures, energy-efficient execution should become a first-class
design objective. We call for greater attention to
programmable RAN compute substrates with elastic execution,
domain-aware data movement, and fine-grained power
management. Energy-efficient next-generation RANs require not only
better orchestration but also better computing substrates.

\begin{acks}
This work was supported in part by the National Natural Science Foundation
of China (NSFC) under Grants 62271300, in part by the Shanghai Municipal
Science and Technology Commission under grants 25DP1501502.
\end{acks}


\end{document}